\pdfoutput=1
\documentclass[aps,prb,onecolumn,showkeys,longbibliography,amsmath,amssymb,a4paper]{revtex4-2}
\usepackage[T1]{fontenc}
\usepackage[utf8]{inputenc}
\usepackage{lmodern}
\usepackage{graphicx}
\usepackage{xcolor}
\usepackage{bm}
\usepackage[colorlinks=true,allcolors=blue!50!black]{hyperref}
\begin{document}
\title{Effective thermoelectric properties of a two-dimensional doubly periodic medium with restructuring}
\author{A. A. Snarskii}
\email{asnarskii@gmail.com}
\author{I. A. Nakonechnyi}
\author{E. V. Lukianenko}
\affiliation{National Technical University of Ukraine ``Igor Sikorsky Kyiv Polytechnic Institute'', Beresteiskyi Ave. 37, Kyiv 03056, Ukraine}
\begin{abstract}
The restructuring problem --- a change in the structure of a composite without a change in the phase concentrations --- is considered in the part concerning the change of its effective properties. The simplest model is chosen: a two-dimensional doubly periodic two-phase medium in which circular inclusions of two radii form two square lattices in a matrix. Restructuring is modelled by changing the inclusion radius ratio \(\beta = r/R\) at a fixed concentration of the first phase. The effective conductivity is calculated by the multipole method and verified by the finite element method. Complicating the structure --- going from identical inclusions (a singly periodic structure) to inclusions of two sizes (a doubly periodic one) --- decreases the effective conductivity if the inclusions conduct better than the matrix and increases it otherwise. The extremum is reached at the same radius ratio \(\beta^*\) for all phase conductivity ratios. The effective thermoelectric coefficients are found by the isomorphism method, which reduces the thermoelectric problem to two conductivity problems for the same structure. For metallic inclusions in a thermoelectric matrix, complicating the structure decreases the effective electrical and thermal conductivities and increases the thermopower and the thermoelectric figure of merit, which nevertheless remains below that of the matrix.
\end{abstract}
\keywords{restructuring, doubly periodic structure, effective conductivity, effective thermoelectric properties, isomorphism method, composite}
\maketitle

\noindent{\small This is an English translation of the article submitted to \textit{J.~Thermoelectricity} (in Ukrainian). For the international reader, the review of earlier work has been slightly extended: seven references were added (see the note at the end of the paper). The results are the same as in the original article.}

\section{Introduction}

Composite materials in which external factors cause so-called restructuring --- a change in the arrangement, size, shape and other characteristics of the inclusions without a change in their concentration --- are currently being actively studied. Such materials include, in particular, magnetoactive elastomers \cite{Stoll2014,Forster2013,BorinSaphiannikovaRomeis2026}: in an external magnetic field the inclusions (micrometer-sized carbonyl iron particles) are displaced, which leads to a colossal increase in the effective elastic moduli. Owing to this, magnetoactive elastomers are used in a wide variety of fields, from biomedical engineering to robotics \cite{Li2014,KimZhao2022}. Thermoelectric systems in which the arrangement of particles changes in a magnetic field are also being studied: ferrofluids \cite{Salez2019} and polymer films formed in a field \cite{Zarubin2018}.

The theoretical description of the effective properties of materials with restructuring is insufficiently developed. The existing theoretical approaches (methods for calculating the effective properties of composites \cite{Torquato2002,Milton2002,Snarskii2016}) do not describe the restructuring process. For the most part, these methods determine the concentration dependences of the effective coefficients or elastic moduli, but even in the first approximation they do not make it possible to describe how the properties depend, for example, on the relative sizes of the inclusions.

One of the most widely used approximations for determining effective coefficients, the effective medium approximation (EMA), is based on self-consistency: each grain of each phase is regarded as embedded in a homogeneous effective medium, and the field fluctuation averaged over all grains is zero \cite{Bruggeman1935,Landauer1952,Snarskii2016}. Therefore the EMA equations for the effective coefficients contain only the concentrations \(p_i\), whereas the size of the inclusions, neither relative nor absolute, does not enter them. In the percolation formulation (in the critical region of concentrations, near the percolation threshold), geometric sizes do not enter the calculation either.

In Refs. \cite{Snarskii2019PhysA,Snarskii2021JMMM,Snarskii2025UJP}, the effect of restructuring on the effective magnetic permeability, dielectric permittivity and elastic moduli was described using a modified EMA (the BL approximation, or the Budiansky approximation \cite{Budiansky1965}) into which a percolation threshold shift parameter was introduced phenomenologically (following the idea proposed in Ref. \cite{Mitsumata2013}). Determining the dependence of this shift on the external magnetic field makes it possible to describe the result of restructuring (the change in the effective properties), but not the change in the structure of the medium itself --- the formation of clusters of densely packed inclusions, the growth of some inclusions relative to others, and so on.

Therefore, the primary task is to propose and study at least the simplest model inhomogeneous structure with inclusions of different sizes and to describe how this particular restructuring mechanism, a change in the inclusion sizes, affects the effective properties of the medium.

\section{Conductivity problem}

For the analysis we chose a two-dimensional doubly periodic two-phase model. The first phase, with conductivity \(\sigma_1\), consists of two square lattices of circular inclusions. For convenience, one of the lattices is shown in the figures in light gray (orange in the color version) and the other in dark gray (blue in the color version). Hereafter these two parts of the first phase are called sub-phases: inclusions of radius \(R\) (light gray) and inclusions of radius \(r\) (dark gray). The radius ratio is denoted \(\beta = r/R\). The concentration (area fraction) of the first phase is \(p\) and, according to Fig. 1,
\[
p = \frac{\pi r^2 + \pi R^2}{a^2} . \tag{1}
\]

\begin{figure}
\centering
\includegraphics[width=6.2cm]{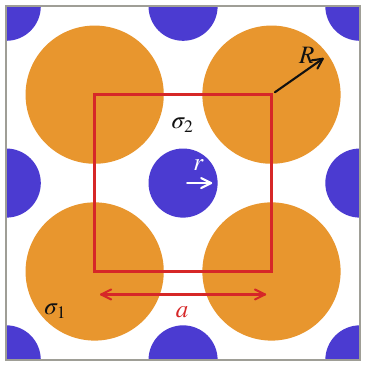}
\caption{Cell of the periodic conducting structure. Light-gray and dark-gray (orange and blue in the color version) inclusions of the first phase with conductivity \(\sigma_1\) are embedded in the matrix (white), which is the second phase with conductivity \(\sigma_2\). The unit cell of the periodic structure, of size \(a\), is shown in red.}
\end{figure}

Here restructuring means a relative change in the concentrations (sizes) of the two sub-phases (light gray and dark gray) without a change in their total concentration, i.e., a change in \(\beta = r/R\) at \(p = \mathrm{const}\) (Fig. 2(b)).

To determine the effect of restructuring on the effective conductivity, we pose the problem of the distribution of potentials, currents and fields in the inhomogeneous medium. In each phase, the local Ohm's law and the equations of steady current flow (Maxwell's equations) hold,
\[
\mathbf j = \sigma\mathbf E,\qquad \operatorname{div}\mathbf j = 0,\qquad \operatorname{rot}\mathbf E = 0, \tag{2}
\]
where \(\mathbf j\) is the electric current density, \(\sigma\) is the conductivity, which is constant within each phase,
\(\mathbf E = -\nabla\varphi\) is the electric field, and \(\varphi\) is the electrostatic potential. At the interfaces between the phases (with different conductivities), the boundary conditions of continuity of the potential and of the normal component of the current hold; in terms of the potential they read
\[
\varphi^-\big|_\Gamma = \varphi^+\big|_\Gamma,\qquad
\sigma_1\frac{\partial\varphi^-}{\partial n}\bigg|_\Gamma = \sigma_2\frac{\partial\varphi^+}{\partial n}\bigg|_\Gamma . \tag{3}
\]

For a single square lattice of identical inclusions, the solution of this problem in the form of series of special functions was obtained in Ref. \cite{Rayleigh1892}, and accurate numerical values were tabulated in Ref. \cite{Perrins1979}; for several inclusions per cell, in particular for two sublattices with different radii, it was obtained in Refs. \cite{Mityushev2001,MoosaviSarkomaa2003}. An approximate solution for a three-component medium with circular inclusions of two kinds was obtained earlier in Ref. \cite{Emets1998}, and two-dimensional three-component periodic models were studied numerically in Ref. \cite{BalagurovKashin2002}. We also performed a direct numerical simulation of the problem by the finite element method (Appendix A).

Figure 2 shows the main result of the calculations: the dependence of the effective conductivity \(\sigma_e\) on the restructuring parameter \(\beta = r/R\) at \(p = 0.75\) for two phase conductivity ratios, \(\sigma_1/\sigma_2 = 10\) and \(10^3\); the structures at different \(p\) are shown in Fig. 2(b).

\begin{figure}
\centering
\includegraphics[width=16cm]{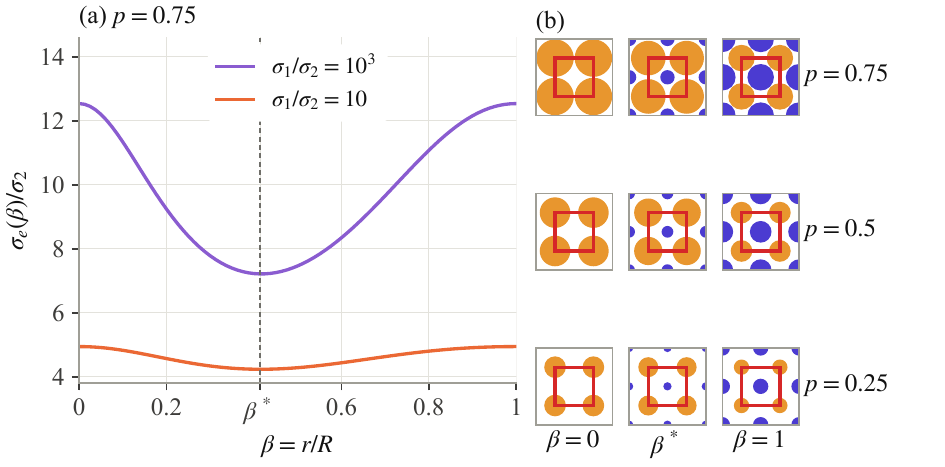}
\caption{(a) Effective conductivity \(\sigma_e\) versus the restructuring parameter \(\beta = r/R\) at \(p = 0.75\) for \(\sigma_1/\sigma_2 = 10\) and \(10^3\); the dashed vertical line marks \(\beta^*\). (b) The structure (relative sizes of the sub-phase inclusions): from left to right, \(\beta\) increases from 0 to 1 (\(\beta = 0\), \(\beta^*\), 1); from top to bottom, the concentration of the first phase decreases from \(p = 0.75\) to \(p = 0.25\).}
\end{figure}

As seen from Fig. 2, for this type of restructuring the effective conductivity \(\sigma_e(\beta)\) depends non-monotonically on \(\beta\); its maximum value is reached at \(\beta = 0\) and \(\beta = 1\), i.e., when the structure is singly periodic and contains only one type of inclusion (all inclusions have the same radius, and the division of the inclusions into the first and second sub-phases loses its meaning). The minimum value \(\sigma_e^{\min}\) is reached at \(\beta = \beta^*\) for all conductivity ratios \(\sigma_1/\sigma_2\) considered (Fig. 2(a)). The depth of the minimum of \(\sigma_e\) depends on the ratio \(\sigma_1/\sigma_2\) and on the concentration \(p\) of the first phase. We define it as
\[
\Delta = \frac{\sigma_e(\beta = 0) - \sigma_e(\beta^*)}{\sigma_e(\beta = 0)} . \tag{4}
\]

The dependence of \(\Delta\) on the concentration is shown in Fig. 3. At \(\sigma_1/\sigma_2 = 1000\), the depth of the minimum increases by more than five orders of magnitude.

\begin{figure}
\centering
\includegraphics[width=9cm]{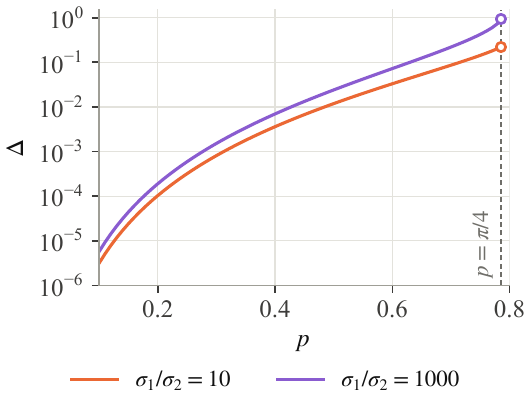}
\caption{Normalized depth of the minimum \(\Delta\) (4) versus the concentration \(p\) of the first phase for \(\sigma_1/\sigma_2 = 10\) and 1000 (logarithmic scale).}
\end{figure}

\section{Effect of restructuring on thermoelectric properties}

Let us now consider the effective thermoelectric coefficients of a two-phase medium (see Fig. 1). Instead of the local Ohm's law, we now have relations that link the electric current \(\mathbf j\) and the entropy flux \(\mathbf s = \mathbf q/T\) (\(\mathbf q\) is the heat flux), on the one hand, with the electric field \(\mathbf E\) and the temperature gradient \(\mathbf g = -\nabla T\), on the other. At each point of the medium
\[
\mathbf j = \sigma\mathbf E + \gamma\mathbf g,\qquad \mathbf s = \gamma\mathbf E + \chi\mathbf g, \tag{5}
\]
where \(\sigma\) is, as before, the local conductivity, \(\chi = (\kappa/T)(1 + ZT)\), \(\kappa\) is the thermal conductivity,
\(\gamma = \sigma\alpha\), \(\alpha\) is the differential thermopower (Seebeck coefficient), and \(Z = \sigma\alpha^2/\kappa\) is the thermoelectric figure of merit (or the Ioffe number) \cite{Rowe2006}. Thermoelectric effects enter the cross terms in (5), which couple thermal and electrical phenomena.

The effective properties of an inhomogeneous medium are determined by the effective values of the coefficients that relate the volume-averaged fluxes \(\langle\mathbf j\rangle\), \(\langle\mathbf s\rangle\) and fields \(\langle\mathbf E\rangle\),
\(\langle\mathbf g\rangle\):
\[
\begin{aligned}
\langle\mathbf j\rangle &= \sigma_e\langle\mathbf E\rangle + \gamma_e\langle\mathbf g\rangle,\qquad
\langle\mathbf s\rangle = \gamma_e\langle\mathbf E\rangle + \chi_e\langle\mathbf g\rangle,\\
\gamma_e &= \sigma_e\alpha_e,\qquad \chi_e = \frac{\kappa_e}{T}\,(1 + Z_eT),\qquad Z_e = \frac{\sigma_e\alpha_e^2}{\kappa_e}
\end{aligned} \tag{6}
\]
The effective thermoelectric coefficients of inhomogeneous media can be calculated in the same approximations as for the conductivity problem (in the absence of thermoelectric phenomena), i.e., the one-flow problem. For example, in the self-consistent Bruggeman--Landauer approximation \cite{Bruggeman1935,Landauer1952} (for the thermopower, see Ref. \cite{WebmanJortnerCohen1977}), instead of the local conductivities \(\sigma_1\) and \(\sigma_2\) one can use the matrices of the thermoelectric coefficients of the phases (\(\gamma_j\), \(\chi_j\) as in (5))
\[
\hat A_1 = \begin{pmatrix} \sigma_1 & \gamma_1\\ \gamma_1 & \chi_1 \end{pmatrix},\qquad
\hat A_2 = \begin{pmatrix} \sigma_2 & \gamma_2\\ \gamma_2 & \chi_2 \end{pmatrix} . \tag{7}
\]

The same applies to three- and multicomponent media.

For two-component media, there is a method of reducing the two-flow (thermoelectric) problem to the one-flow problem (the conductivity problem). It was first proposed in Ref. \cite{Straley1981}, was subsequently developed \cite{Halpern1983,BergmanLevy1991} (exact universal relations for two-phase composites with cross moduli were obtained in Ref. \cite{MilgromShtrikman1989}; see also the detailed treatment in Ref. \cite{Balagurov1983}), and now has many modifications (for details, see Ref. \cite{Snarskii2016}). Here we use the variant proposed by A. M. Dykhne \cite{Dykhne1980pc} (see also Ref. \cite{Snarskii2016}) and described in detail in Ref. \cite{Ivanova2025PCSS}; its derivation is given in Appendix B. The method does not require solving a separate thermoelectric problem: the effective coefficients are expressed through the solutions of two one-flow problems, namely, conductivity problems (2)--(3) for the same structure.

The one-flow problem is the same conductivity problem (2)--(3) for the structure of Fig. 1, but with the phase conductivities \(\mu_j^m = \sigma_j + K_m\gamma_j\), \(j = 1, 2\), \(m = I, II\), where \(K_I\) and \(K_{II}\) are the roots of the quadratic equation (B7), whose coefficients are determined by the thermoelectric parameters of the phases \(\sigma_1\), \(\sigma_2\), \(\alpha_1\), \(\alpha_2\), \(\chi_1\), \(\chi_2\) (Appendix B). Its effective conductivity equals \(\mu_2^m f^e(h_m, p, \beta)\), where \(f^e(h, p, \beta) = \sigma_e/\sigma_2\) is the normalized effective conductivity found in Sec. II, and
\[
h_m = \frac{\mu_2^m}{\mu_1^m} = \frac{\sigma_2(1 + K_m\alpha_2)}{\sigma_1(1 + K_m\alpha_1)},\qquad m = I, II. \tag{8}
\]
In terms of these two effective conductivities, the effective thermoelectric coefficients are expressed as
\[
\begin{aligned}
\sigma_e &= \frac{K_{II}\,\mu_2^{I}f^e(h_I) - K_I\,\mu_2^{II}f^e(h_{II})}{K_{II} - K_I},\qquad
\alpha_e = \frac{\mu_2^{I}f^e(h_I) - \mu_2^{II}f^e(h_{II})}{K_I\,\mu_2^{II}f^e(h_{II}) - K_{II}\,\mu_2^{I}f^e(h_I)},\\
\chi_e &= \frac{\omega_I\,\mu_2^{I}f^e(h_I) - \omega_{II}\,\mu_2^{II}f^e(h_{II})}{K_I - K_{II}},
\end{aligned} \tag{9}
\]
where \(\omega_I\) and \(\omega_{II}\) are determined by the phase parameters (Appendix B); the arguments \(p\), \(\beta\) of \(f^e\) are omitted.
The thermal conductivity \(\kappa_e\) and the figure of merit \(Z_e\) follow from (6).

The calculation was performed for the set of phase parameters of Ref. \cite{SnarskiiIvanovaFedotov2023JTE}: the matrix is a thermoelectric (\(Z_2T = 0.64\)), and the inclusions are a metal (\(\alpha_1 = 0\)). To trace the role of the contrast, only the conductivity of the inclusions was varied: \(\sigma_1/\sigma_2 = 10\), 100, and 1560 (the full parameters are given in Appendix A).

\begin{figure}
\centering
\includegraphics[width=16cm]{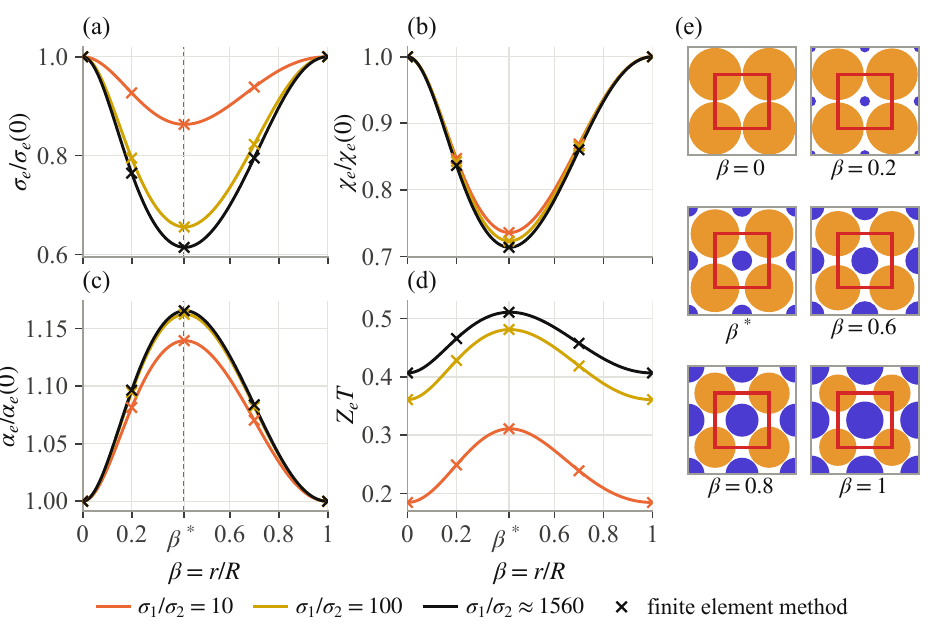}
\caption{Change in the effective thermoelectric coefficients along the restructuring path at \(p = 0.75\): (a)--(c) \(\sigma_e\), \(\chi_e\), \(\alpha_e\) normalized to their values at \(\beta = 0\); (d) \(Z_eT\); (e) structures at \(p = 0.75\) for \(\beta = 0\), 0.2, \(\beta^*\), 0.6, 0.8, and 1. The inclusions are a metal, and the matrix is a thermoelectric; only \(\sigma_1\) is varied. Lines, isomorphism method; crosses, solution of the coupled problem (5) by the finite element method without it (Appendix A). The dashed vertical line marks \(\beta^*\).}
\end{figure}

As seen from Fig. 4, each of the quantities has an extremum near \(\beta^*\): \(\sigma_e\) and \(\chi_e\) have a minimum, and \(\alpha_e\) and \(Z_eT\) have a maximum. For the set of Ref. \cite{SnarskiiIvanovaFedotov2023JTE}, going from \(\beta = 0\) to \(\beta^*\) decreases \(\sigma_e\) by 38.5\% and \(\kappa_e\) by 33.6\% and increases \(\alpha_e\) by 16.5\% and \(Z_eT\) by 25.6\% (from 0.41 to 0.51); for all conductivity ratios \(\sigma_1/\sigma_2\) considered, \(Z_eT\) remains below that of the matrix (\(Z_2T = 0.64\)). As \(\sigma_1/\sigma_2\) decreases, the change in \(\sigma_e\) becomes weaker, whereas the change in \(Z_eT\) becomes stronger.

\section{Discussion}

The restructuring problem can be divided into at least two parts. The first is the study of the physical mechanisms that lead to restructuring (for example, the alignment of particles into chains by a magnetic field during the curing of a polymer matrix \cite{BorinSaphiannikovaRomeis2026}, the formation of a self-organized network of a conducting polymer during the phase separation of a blend \cite{Yoon1993}, and the remodeling of the matrix by contractile cells \cite{Glinowiecki2026}) and the description of the restructuring process itself. The second is the study of the change in the effective properties upon restructuring (see, e.g., Ref. \cite{PysarenkoChystiakov2026}). Here the second problem is considered.

Solving the second problem requires methods for calculating the effective kinetic coefficients in the case where the phase concentrations do not change and only the structure changes, for example, the size or shape of the inclusions. Even for the random inhomogeneous two-phase medium, which has by now been studied well and in detail, there is no developed method for such a calculation. The known approaches, the effective medium approximation (effective medium theory) and percolation theory, do not include among their input quantities any factors describing a change in shape. Therefore, as a first step, we chose here the simplest possible case: a two-phase two-dimensional doubly periodic medium in which the problem of the effect of the relative sizes of the inclusions on the effective conductivity and thermoelectric properties can be posed.

We studied how the effective conductivity and the effective thermoelectric coefficients change with the concentration of the inclusions and their relative size. When the inclusions are of the same size, the structure of the medium is relatively simple, namely singly periodic. When the inclusion sizes differ, the structure is more complex, namely doubly periodic. The effective conductivity then changes: if the conductivity of the inclusions is greater than that of the matrix, the effective conductivity decreases (Fig. 2); if it is smaller, the effective conductivity increases.

It is of considerable interest to study and understand whether this behavior is a general regularity, i.e., whether the effective conductivity of a medium with conducting inclusions decreases as its structure becomes more complex in other cases of restructuring as well.

\section{Conclusions}

The simplest model of restructuring is proposed: a redistribution of the sizes of the inclusions of two square lattices at a fixed concentration of the first phase. The effective conductivity is calculated by the multipole method and verified by the finite element method (Appendix A).

The effective conductivity depends non-monotonically on the inclusion radius ratio \(\beta\), and its extremum is reached at the same \(\beta^*\) for all phase conductivity ratios considered. If the inclusions conduct better than the matrix, this extremum is a minimum. The depth of the minimum increases with the concentration of the inclusions and with the phase conductivity ratio (Fig. 3).

The isomorphism method reduces the calculation of the effective thermoelectric coefficients to two conductivity problems for the same structure. For metallic inclusions in a thermoelectric matrix \cite{SnarskiiIvanovaFedotov2023JTE}, restructuring to \(\beta^*\) noticeably decreases the effective electrical and thermal conductivities and increases the thermopower and the thermoelectric figure of merit; the figure of merit nevertheless remains below that of the matrix.

\begin{acknowledgments}
The authors are grateful to Maksym Zhenirovskyy and I. Bezsudnov for discussions of the issues addressed in this work.

This work was carried out with the support of the Laboratory named after Professor V. M. Horshkov, which was established at the Faculty of Physics and Mathematics of Igor Sikorsky Kyiv Polytechnic Institute by DataRoot Labs and Ukraine Future Tech Minds (UFTM). The authors are grateful to DataRoot Labs and UFTM for sponsoring this project and for mentorship in the use of software tools for the numerical part of this work (multipole and finite element calculations).

\emph{Note on the translation.} References \cite{Perrins1979,Emets1998,BalagurovKashin2002,WebmanJortnerCohen1977,MilgromShtrikman1989,Balagurov1983,Dykhne1980pc} were added in the English translation; they are absent from the original article.
\end{acknowledgments}

\appendix

\section{Numerical modeling}

Problem (2)--(3) was solved by the multipole method, and the results were verified by the finite element method.

\textbf{Multipole method}, in the version for two types of inclusions proposed in Refs. \cite{Balagurov2001a,MoosaviSarkomaa2003}. The potential in the matrix is represented as a series in the multipoles of both sublattices with the lattice sums of the square lattice; the coefficients are found from boundary conditions (3).

\textbf{The finite element method} was used for an independent check of \(\sigma_e\) and for solving the coupled thermoelectric problem (5) without the isomorphism method. Owing to the symmetry of the structure, the problem was solved on a quarter of the cell,
\([0, a/2]^2\). The lines \(x = 0\), \(a/2\) and \(y = 0\), \(a/2\) pass through the centers of the inclusions and are mirror symmetry axes of the
structure. Therefore, for an average field (and an average temperature gradient) along \(x\), the first two lines are equipotentials
(for problem (5), they are also isotherms), and the potential (and the temperature) is prescribed on them, whereas the flux through the other two lines is zero.
A mesh refined in the gaps between the inclusions was generated, and the problem was solved using the open-source software
packages \cite{GeuzaineRemacle2009,Baratta2023}.

\textbf{Phase parameters} (the set of Ref. \cite{SnarskiiIvanovaFedotov2023JTE}): the matrix is a thermoelectric (\(\sigma_2 = 3.21\cdot 10^4\) S/m, \(\alpha_2 = 200~\mu\mathrm{V/K}\), \(\chi_2 = 3.3\cdot 10^{-3}\) W/(m·K\(^2\)); \(Z_2 = 2.12\cdot 10^{-3}\) K\(^{-1}\), \(Z_2T = 0.64\)), and the inclusions are a metal (\(\sigma_1 = 5\cdot 10^7\) S/m, \(\alpha_1 = 0\), \(\chi_1 = 0.1\) W/(m·K\(^2\)); \(Z_1 = 0\), since \(\alpha_1 = 0\)), \(T = 300\) K; \(\kappa_1 = T\chi_1 = 30\) W/(m·K). This set corresponds to \(\sigma_1/\sigma_2 \approx 1560\); only \(\sigma_1\) was varied.

\section{Isomorphism method}

Here we give the complete chain of formulas of the isomorphism method in the variant of Ref. \cite{SnarskiiIvanovaFedotov2023JTE}. Equations
(B1)--(B4) correspond to Eqs. (11)--(16) of that work, (B6)--(B7) to (17)--(18), (B8)--(B10) to (19)--(22), and (B11) to (23)--(24).

For the two-phase case, the transition from the two-flow (thermoelectric) system to the one-flow system (the conductivity problem)
proceeds as follows. We add the two flux equations (5), having first multiplied the second one by a constant \(K\):
\[
\mathbf j + K\mathbf s = (\sigma + K\gamma)(\mathbf E + \omega\mathbf g),\qquad
\omega = \frac{\gamma + K\chi}{\sigma + K\gamma} . \tag{B1}
\]
The local coefficients \(\sigma\), \(\gamma = \sigma\alpha\), and \(\chi = (\kappa/T)(1 + ZT)\) can take two values (in the first and
second phases). Let us pass in (B1) to a one-flow system. We introduce a new current \(\mathbf i\) and a new field \(\boldsymbol\varepsilon\),
\[
\mathbf i = \mathbf j + K\mathbf s,\qquad \boldsymbol\varepsilon = \mathbf E + \omega\mathbf g, \tag{B2}
\]
and a new ``conductivity'' \(\mu = \sigma + K\gamma\):
\[
\mathbf i = \mu\boldsymbol\varepsilon . \tag{B3}
\]
The new fields and currents must satisfy the same equations as \(\mathbf j\), \(\mathbf s\), \(\mathbf E\), and \(\mathbf g\)
(\(\operatorname{div}\mathbf j = 0\), \(\operatorname{div}\mathbf s = 0\), \(\operatorname{rot}\mathbf E = 0\),
\(\operatorname{rot}\mathbf g = 0\)):
\[
\operatorname{div}\mathbf i = 0,\qquad \operatorname{rot}\boldsymbol\varepsilon = 0 . \tag{B4}
\]
This is possible when the constant \(K\) and the corresponding constant \(\omega\) do not depend on the coordinates. In a two-phase medium,
\(\omega\) takes the values
\[
\frac{\gamma_1 + K\chi_1}{\sigma_1 + K\gamma_1}\quad\text{and}\quad\frac{\gamma_2 + K\chi_2}{\sigma_2 + K\gamma_2} \tag{B5}
\]
in the first and second phases, respectively, and the condition that it be independent of the coordinates, i.e., take equal values in different phases, reads
\[
\frac{\gamma_1 + K\chi_1}{\sigma_1 + K\gamma_1} = \frac{\gamma_2 + K\chi_2}{\sigma_2 + K\gamma_2} . \tag{B6}
\]
By solving the quadratic equation (B6),
\[
(\chi_1\gamma_2 - \chi_2\gamma_1)K^2 + (\chi_1\sigma_2 - \chi_2\sigma_1)K + \gamma_1\sigma_2 - \gamma_2\sigma_1 = 0 , \tag{B7}
\]
we find two possible values of the constants \(K\) and \(\omega\): \(K_I\), \(K_{II}\) and \(\omega_I\), \(\omega_{II}\). Hereafter, Roman numerals are used for the values of these
constants to distinguish them from the indices 1 and 2, which denote the values of the local coefficients in the first and
second phases. For convenience, these indices may be written as either superscripts or subscripts in some expressions.

Since \(\sigma_j\chi_j - \gamma_j^2 = \sigma_j\kappa_j/T > 0\) in each phase, both roots \(K_I\) and \(K_{II}\) are real, and \(h_I\) and \(h_{II}\)
are real and positive.

Introducing effective values for the one-flow problem (B3), we have
\[
\langle\mathbf i\rangle = \mu^e\langle\boldsymbol\varepsilon\rangle , \tag{B8}
\]
where \(\mu^e\) is a function of the local coefficients of the first and second phases,
\[
\mu_1 = \sigma_1 + K\gamma_1,\qquad \mu_2 = \sigma_2 + K\gamma_2 , \tag{B9}
\]
of the concentration, and of other parameters. For the structure of Fig. 1, the one-flow problem is the conductivity problem (2)--(3) with
the phase ``conductivities'' \(\mu_1\) and \(\mu_2\); therefore, \(\mu^e = \mu_2 f^e(\mu_2/\mu_1)\) (Sec. III). Averaging expression (B1) and taking into account that we have two sets of \(K\) and \(\omega\), we obtain
\[
\begin{aligned}
\langle\mathbf j\rangle + K_I\langle\mathbf s\rangle &= \mu^e_I\,(\langle\mathbf E\rangle + \omega_I\langle\mathbf g\rangle),\\
\langle\mathbf j\rangle + K_{II}\langle\mathbf s\rangle &= \mu^e_{II}\,(\langle\mathbf E\rangle + \omega_{II}\langle\mathbf g\rangle),
\end{aligned} \tag{B10}
\]
where \(\mu^e_m = \mu_2^m f^e(h_m)\), \(m = I, II\). Solving (B10) for \(\langle\mathbf j\rangle\) and \(\langle\mathbf s\rangle\) and
comparing the result with (6), we find the effective thermoelectric coefficients given in (9):
\[
\begin{aligned}
\sigma_e &= \frac{K_{II}\,\mu_2^{I}f^e(h_I) - K_I\,\mu_2^{II}f^e(h_{II})}{K_{II} - K_I},\qquad
\gamma_e = \frac{\mu_2^{I}f^e(h_I) - \mu_2^{II}f^e(h_{II})}{K_I - K_{II}},\\
\chi_e &= \frac{\omega_I\,\mu_2^{I}f^e(h_I) - \omega_{II}\,\mu_2^{II}f^e(h_{II})}{K_I - K_{II}}
= \frac{K_I\,\mu_2^{I}f^e(h_I) - K_{II}\,\mu_2^{II}f^e(h_{II})}{K_IK_{II}(K_{II} - K_I)},
\end{aligned} \tag{B11}
\]
where \(\alpha_e = \gamma_e/\sigma_e\).

The last form in (B11) follows from the equality \(K_{II}\omega_I = K_I\omega_{II} = -1\). By the definition of \(\omega\), this equality is equivalent to
\(\sigma_j + (K_I + K_{II})\gamma_j + K_IK_{II}\chi_j = 0\), and, by Vieta's formulas for (B7), to the vanishing of the determinant with the rows \((\sigma_j, \gamma_j, \chi_j)\), \((\sigma_1, \gamma_1, \chi_1)\), and \((\sigma_2, \gamma_2, \chi_2)\); for \(j = 1, 2\), this determinant has two identical rows.

\bibliography{refs_en}
\end{document}